\documentclass[aps,prd,reprint,superscriptaddress,nofootinbib,floatfix]{revtex4-2}

\usepackage{amsmath,amssymb,bm}
\usepackage{graphicx}
\usepackage{xcolor}
\colorlet{RED}{red}
\usepackage{booktabs}
\usepackage{siunitx}
\usepackage{microtype}
\usepackage[hidelinks]{hyperref}
\newcommand{\dd}{\mathrm{d}}
\newcommand{\dphi}{\delta_{-2}}
\newcommand{\bmd}{\beta_{3}}

\begin{document}

\title{Extending Pretrained Gravitational-Wave Inference to Higher-Dimensional Parameter Spaces}

\author{Qianyun Yun}
\email{yqy12238@gmail.com}
\affiliation{School of Physics and Astronomy, Shanghai Jiao Tong University, 800 Dongchuan Rd., Minhang District, Shanghai 200240, China}
\author{Wenbiao Han}
\email[Corresponding author: ]{wbhan@shao.ac.cn}
\affiliation{Shanghai Astronomical Observatory, Chinese Academy of Sciences, 80 Nandan Road, Shanghai 200030, China}
\affiliation{School of Fundamental Physics and Mathematical Sciences, Hangzhou Institute for Advanced Study, University of Chinese Academy of Sciences, Hangzhou 310024, China}
\affiliation{School of Astronomy and Space Science, University of Chinese Academy of Sciences, Beijing 100049, China}

\author{Haiguang Xu}
\email[Corresponding author: ]{hgxu@sjtu.edu.cn}
\affiliation{School of Physics and Astronomy, Shanghai Jiao Tong University, 800 Dongchuan Rd., Minhang District, Shanghai 200240, China}

\date{\today}

\begin{abstract}
Neural posterior estimation~(NPE) enables rapid gravitational-wave inference, but
extending pretrained models to additional physical parameters typically requires
retraining.  We introduce a physics-gated low-rank adaptation
method that extends a pretrained DINGO model from $D$ to $(D+1)$ dimensions
while keeping the original network frozen.  With less than $0.05\%$ of the
original model's parameters trainable, the method constructs a joint posterior
over the original and additional parameters.  We test the method on two
beyond-general-relativity waveform extensions: a
theory-independent $-1\mathrm{PN}$ phase deformation and modified dispersion.
We validate the method using simulated injections and public O4 gravitational-wave events.  This approach efficiently extends NPE models to new physical parameters and marks a practical step toward a foundation-model paradigm for gravitational-wave inference.
\end{abstract}

\maketitle

\section{Introduction}
The direct detection of gravitational waves (GWs) has opened new opportunities
to study compact-binary astrophysics, cosmology, and fundamental physics
\cite{LIGO2016,Will2014,YunesPretorius2009,Cornish2011,LVKTestsGR,Saenger2026}.
Bayesian parameter estimation (PE) lies at the core of this program: it
translates noisy strain data into posterior distributions over source masses,
spins, distances, sky locations, and potential deviations from general
relativity (GR).  As the catalog of detected binaries continues to grow across
current and upcoming observing runs, accurate and rapid PE is increasingly
essential for both population studies and precision tests of GR.

Traditional Bayesian inference methods---such as Markov chain Monte Carlo and
nested sampling---repeatedly generate waveforms and evaluate likelihoods for
each event, making PE computationally expensive
\cite{CutlerFlanagan1994,Veitch2015,Ashton2019,Biwer2019,CornishLittenberg2015,Cornish2021}.
To improve the efficiency of GW data analysis, neural posterior estimation
(NPE) has been developed using simulated signals for training
\cite{Green2021,Dax2021}.  In particular, DINGO employs conditional normalizing
flows to estimate posterior distributions of GW signal parameters
\cite{Rezende2015,Papamakarios2021,Cranmer2020}.  It reproduces the results of
conventional Bayesian inference while reducing the inference time for a single
event from days to minutes \cite{Dax2021,Dax2023}.

However, training a neural posterior estimator introduces another
computational cost.  Once trained, an NPE model is usually limited to the
waveform family used during training.  When new physical effects are
introduced---such as environmental effects \cite{Barausse2014}, modified
propagation laws \cite{Will1998,Mirshekari2012}, or deviations from GR
\cite{YunesPretorius2009,Cornish2011,MirshekariWill2013,Yagi2016,Yunes2016,Nair2019,
Perkins2022,LVKTestsGR}---additional simulations and
network retraining are often required to estimate the new joint posterior.
For example, Su \emph{et al.}~\cite{Su2026DINGOTGR} recently demonstrated the
effectiveness of this approach for multiparameter tests of GR.  Repeating this
process for each new waveform extension, however, remains computationally
expensive~\cite{Dax2021}.  This raises the question of whether a pretrained
posterior estimator can be extended to incorporate new physical parameters at a
low computational cost.

We use low-rank adaptation (LoRA) \cite{Hu2021}, which keeps pretrained weights
fixed while training a small number of additional parameters.  Starting from
the publicly released O4 low-chirp-mass DINGO model trained with SEOBNRv5HM
waveforms \cite{DINGOZenodo,SEOBNRv5HM}, we extend its $D$-dimensional posterior
to a $(D+1)$-dimensional joint posterior $q(\theta,\lambda\mid d)$, while
keeping the original DINGO network frozen.

We evaluate posterior estimation using simulated GW
signals drawn from the prior distribution and investigate whether the method
can distinguish GR from beyond-GR deviations.  We also apply the method to
publicly available LIGO--Virgo O4 events.

This paper is organized as follows.  Section~II introduces our
physics-gated LoRA method and the two beyond-GR waveform extensions.
Section~III presents the results from simulated injections and O4
observations.  Section~IV discusses the implications of our
work.

\section{Neural network and waveform models}
\subsection{Physics-gated LoRA model}
\begin{figure*}[t]
\centering
\includegraphics[width=.98\textwidth]{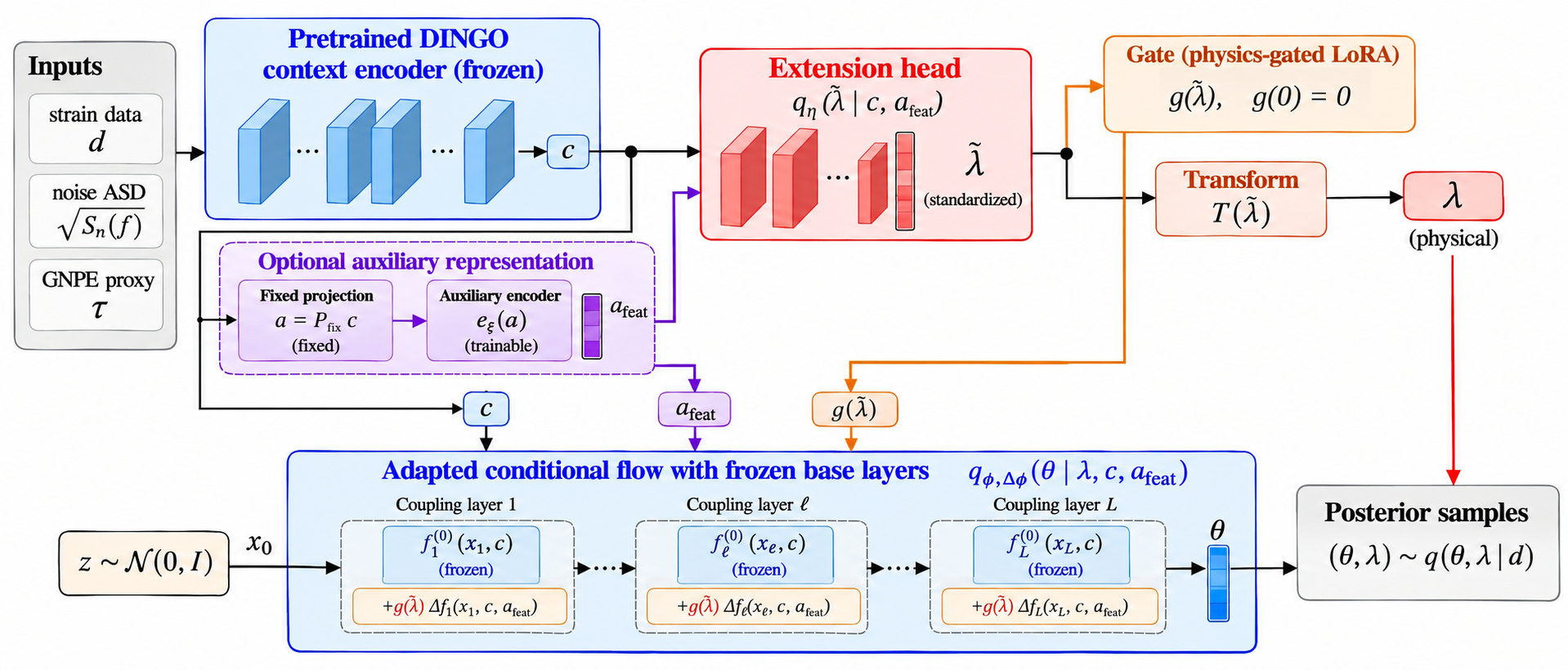}
\caption{Architecture of our physics-gated LoRA--DINGO model. The frozen DINGO encoder extracts context features for the extension head (red) and adapted flow (blue). The additional physical parameter controls the LoRA corrections through a physics gate (orange), producing joint posterior samples $(\theta,\lambda)$.}
\label{fig:architecture}
\end{figure*}

Let $d$ denote the observed GW data, $\theta\in\mathbb{R}^{D}$
the original GR parameters, and $\lambda$ an additional physical
parameter.  We retain the original DINGO architecture, including its
group-equivariant neural posterior estimation (GNPE) components
\cite{DaxGNPE}, and keep all pretrained parameters frozen.  As illustrated in
Fig.~\ref{fig:architecture},
the extended joint posterior is factorized as
\begin{equation}
q(\theta,\lambda\mid d)
=q_{\eta}(\lambda\mid c,a_{\rm feat})
q_{\phi,\Delta\phi}(\theta\mid\lambda,c,a_{\rm feat}),
\label{eq:factorization}
\end{equation}
where $c$ denotes the context features extracted by the frozen DINGO encoder,
and $a_{\mathrm{feat}}$ denotes optional auxiliary features.  The extension
head $q_\eta$ estimates the marginal posterior of $\lambda$ (implemented via a
standardized variable $\tilde{\lambda}$ mapped to $\lambda=T(\tilde{\lambda})$),
while the LoRA-adapted conditional flow $q_{\phi,\Delta\phi}$ models the
conditional posterior of $\theta$ given $\lambda$.

To extend the pretrained flow, we introduce physics-gated LoRA \cite{Hu2021} into the coupling conditioners.  Each conditioner is
modified as
\begin{equation}
f_\ell
=f_\ell^{(0)}(x_\ell,c)
+g(\lambda)\Delta f_\ell(x_\ell,c,a_{\rm feat}),
\label{eq:gated_lora}
\end{equation}
where $f_\ell^{(0)}$ is the frozen GR component,
$\Delta f_\ell$ is a trainable low-rank correction,
and $g$ controls its contribution.

The trainable low-rank correction is defined as
\begin{equation}
 \Delta f_\ell=U_\ell\tanh[D_\ell(x_\ell,c,a_{\rm feat})],
 \label{eq:appendix_lora}
\end{equation}
where $U_\ell$ and $D_\ell$ are trainable low-rank layers.

Rather than modifying the internal weights of the pretrained network, we apply
this correction directly at the conditioner output.  This treats the frozen GR
model as an intact baseline and introduces the beyond-GR effect as a direct
additive perturbation controlled by $g(\lambda)$, while allowing optional
features $a_{\rm feat}$ to enter without altering the pretrained network. The gate is constructed to vanish at the GR limit, i.e.,
$g(0)=0$.  Its specific functional form depends on the physical
extension and is given separately in Secs.~\ref{sec:fti_model}
and~\ref{sec:modified_dispersion_model}.  This condition ensures
\begin{equation}
 q_{\phi,\Delta\phi}(\theta\mid\lambda=0,c,a_{\rm feat})
 =q_\phi^{\rm GR}(\theta\mid c).
 \label{eq:gr_recovery}
\end{equation}
Thus, the pretrained GR conditional flow is recovered in the absence of
deviations from GR.  Only the extension head, low-rank
adapters, and optional auxiliary encoder are trained in our work.
The adapted model can generate joint posterior samples for new events without event-specific retraining.

\subsection{Pretrained DINGO model and training setup}
We adopt the publicly available SEOBNRv5HM--O4--HL--1 model
from Zenodo \cite{SEOBNRv5HM,DINGOZenodo}, which estimates $D=10$ GR parameters
for binary black holes with detector-frame chirp mass
$7\leq\mathcal{M}_c/M_\odot\leq19$, mass ratio $0.125\leq q\leq1$, and a
low-frequency cutoff of \SI{20}{Hz}.

For each waveform extension, we train the LoRA adapters using 30,000
simulated waveforms and evaluate posterior calibration and parameter recovery
on independent test injections.  We enable the optional auxiliary branch in the
FTI experiments to extract supplementary features from the frozen context $c$,
whereas the modified-dispersion experiments disable it and use $c$ directly.

\subsection{Flexible theory-independent phase deformation}
\label{sec:fti_model}

Our first extension introduces a flexible theory-independent~(FTI) $-1$PN phase
deformation
\cite{YunesPretorius2009,YunesHughes2010,Sampson2013,Agathos2014,Mehta2022}
into the SEOBNRv5HM waveform modes.  The dimensionless parameter $\dphi$
modifies the inspiral phase of each $(\ell,m)$ mode by
\begin{equation}
 \Delta\Psi^{\rm FTI}_{\ell m}(f)
 =\frac{3|m|}{256\eta}\dphi
 \left(\frac{2\pi M f}{|m|}\right)^{-7/3},
 \label{eq:fti_phase}
\end{equation}
where $M$ is the detector-frame total mass, $\eta$ is the symmetric mass ratio,
and we set $G=c=1$.

We adopt a uniform prior on $\dphi$ over $[-0.05,0.05]$.
For this extension, the gate is defined as
$g(\tilde{\dphi})=\tanh(\tilde{\dphi}/2)$, where
$\tilde{\dphi}$ is the zero-mean standardized extension parameter, so that
$g(0)=0$ at the GR limit $\dphi=0$.
We also verify that the modified waveform continuously approaches the
original GR waveform as $\dphi\to0$.

\subsection{Modified dispersion}
\label{sec:modified_dispersion_model}

Our second extension modifies GW propagation rather than binary dynamics via
a cubic ($\alpha=3$) modified-dispersion relation (with $c=1$),
\begin{equation}
E^2=p^2+A_3p^3,
\end{equation}
where $E$ and $p$ are the graviton energy and momentum, and $A_3$ is the
Lorentz-violating dispersion coefficient; the resulting propagation phase
scales as $f^{\alpha-1}=f^2$ \cite{Mirshekari2012}.  We define $\bmd$ as the
accumulated phase at reference frequency \SI{100}{Hz} and reference redshift
$z=0.2$.  Both SEOBNRv5HM polarizations are multiplied by
$\exp[i\Delta\Psi_{\rm md}(f,z)]$, with
\begin{align}
 \Delta\Psi_{\rm md}(f,z)&=\bmd\frac{D_3(z)}{D_3(0.2)}
 \left(\frac{f}{\SI{100}{Hz}}\right)^2,\\
 \frac{D_3(z)}{c}&=\frac{1}{H_0(1+z)^2}\int_0^z
 \frac{1+z'}{\sqrt{\Omega_m(1+z')^3+\Omega_\Lambda}}\,\dd z'.
\end{align}

We adopt a uniform prior on $\bmd$ over $[-0.05,0.05]$ and use the Planck 2018
flat-$\Lambda$CDM cosmology \cite{Planck2018} to convert luminosity distance to
redshift $z$.  The gate is defined as $g(\bmd)=\tanh(\bmd/0.025)$, which
vanishes at the GR limit $\bmd=0$, where the phase correction also vanishes and
the modified waveform continuously recovers GR.

\section{Experiments and results}
\subsection{Ablation study and model selection}
We first assess the contributions of the extension head and the
physics-gated LoRA adapters through an ablation study of the FTI extension.
We compare five configurations: the extension head alone, ungated LoRA at
ranks 8 and 16, and physics-gated LoRA at ranks 8 and 16.

We evaluate posterior-estimation performance using the weighted validation
negative log-likelihood (NLL), defined as
\begin{equation}
 \mathrm{NLL}_{\rm val}
 =-\frac{\sum_i w_i\log q(\theta_i,\lambda_i\mid d_i)}
 {\sum_i w_i},
\end{equation}
where $(\theta_i,\lambda_i,d_i)$ are held-out validation samples and
$w_i\propto\pi(\lambda_i)/p_{\rm val}(\lambda_i)$ (normalized to unit mean) are
prior-correction weights that reweight the stratified validation set---which
oversamples near-GR injections---back to the uniform prior $\pi(\lambda)$;
lower values indicate higher posterior density assigned to the true parameters.

To assess recovery of the pretrained GR flow at the GR limit, we define the
GR-limit error as
\begin{equation}
 \begin{aligned}
 \epsilon_{\rm GR}=\max_i\big|&
 \log q_{\phi,\Delta\phi}
 (\theta_i\mid\lambda=0,c_i,a_{{\rm feat},i})\\
 &-\log q_\phi^{\rm GR}(\theta_i\mid c_i)\big|.
 \end{aligned}
 \label{eq:gr_limit_error}
\end{equation}

The results are summarized in Table~\ref{tab:ablation}.  Ungated LoRA achieves
a lower validation NLL but strongly violates the GR limit
($\epsilon_{\rm GR}\approx 60$), whereas physics-gated LoRA preserves exact GR
recovery ($\epsilon_{\rm GR}=0$) while reducing the validation NLL from
$11.221$ (extension head alone) to $0.984$ at rank 16.  We therefore adopt the
physics-gated rank-16 configuration for all subsequent experiments.

\begin{table*}[t]
\caption{Ablation study of the FTI extension using 30,000 training samples.
All configurations include the auxiliary encoder.
The GR-limit error is the maximum absolute conditional log-density
difference from the frozen GR flow at $\dphi=0$, as defined in
Eq.~\eqref{eq:gr_limit_error}.}
\label{tab:ablation}
\begin{ruledtabular}\begin{tabular}{lcccc}
Model & Trainable & Training time & $\mathrm{NLL}_{\rm val}$ & $\epsilon_{\rm GR}$\\\hline
Extension head only & 17,794 & 1.09 h & 11.221 & 0\\
Ungated LoRA, $r=8$ & 85,234 & 1.69 h & 0.162 & 59.55\\
Ungated LoRA, $r=16$ & 152,674 & 1.21 h & $-0.103$ & 62.55\\
Physics-gated LoRA, $r=8$ & 85,234 & 1.64 h & 2.741 & 0\\
Physics-gated LoRA, $r=16$ & 152,674 & 1.73 h & 0.984 & 0\\
\end{tabular}\end{ruledtabular}
\end{table*}

\subsection{Calibration and degeneracy}

\begin{figure}[t]
    \centering
    \includegraphics[width=\columnwidth]
    {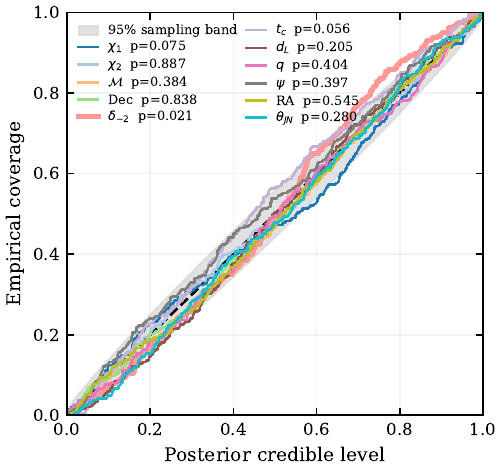}
    \caption{P--P curves for the ten original GR parameters
    and the additional FTI parameter $\dphi$ using
    288 prior-matched injections.
    The diagonal represents ideal calibration, the shaded
    region indicates the 95\% sampling band, and the legend
    reports the KS $p$-values.}
    \label{fig:calibration}
\end{figure}

We assess posterior calibration using simulation-based calibration (SBC)
\cite{Talts2018}.  As shown in Fig.~\ref{fig:calibration}, the rank-16 model
is evaluated on 288 prior-matched injections with 1024 posterior samples each.
The ten original GR parameters have 90\% empirical coverages ranging from
87.5\% to 95.8\%, with all ten yielding Kolmogorov--Smirnov (KS) $p>0.05$.

For the additional parameter $\dphi$, the probability--probability (P--P) curve
shows a residual deviation from ideal calibration over the full prior-matched
test set.  This test set contains many weak signals with network SNR below 5,
where the $-1\mathrm{PN}$ phase deformation is weakly informative and
degenerate with the chirp mass, making the marginal posterior harder for the
extension head to calibrate accurately across the broad SNR range.

Previous studies have shown that constraints on deviations from GR depend
strongly on signal strength and source properties; Mehta \emph{et al.}
\cite{Mehta2022} obtained 90\% bounds of order $10^{-3}$ and $10^{-2}$ for
GW190814-like and GW190412-like signals at SNRs of 25 and 19.1, respectively.
To test calibration in the detectable signal regime, we perform an additional
check using 128 independent injections at fixed network SNR 25, with $\dphi$
drawn from its full prior.  In this regime, the 50\% and 90\% empirical
coverages improve to 46.1\% and 89.1\%, respectively, with a KS $p$-value of
0.217.

\begin{figure}[t]
 \centering
 \includegraphics[width=0.92\columnwidth]{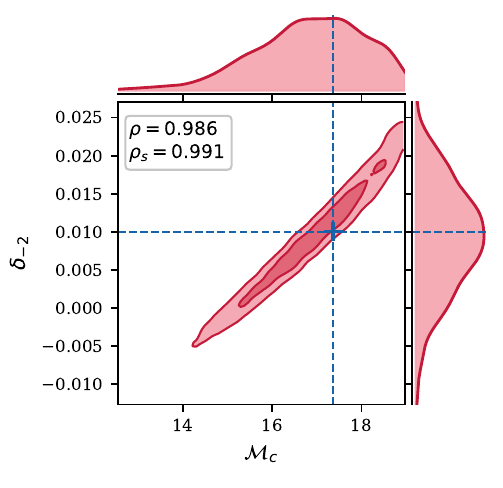}
 \caption{Joint posterior of the detector-frame chirp mass $\mathcal{M}_c$ and
 the FTI $-1$PN parameter $\dphi$ for an injection at network SNR 25.  The
 cross marks the injected values. The inset reports the Pearson ($\rho$) and Spearman ($\rho_s$) correlation coefficients.}
 \label{fig:mc_dphi_degeneracy}
\end{figure}

Figure~\ref{fig:mc_dphi_degeneracy} shows the correlation between the
detector-frame chirp mass $\mathcal{M}_c$ and $\dphi$.  This correlation is
physically expected, as low-PN phase deformations are degenerate with the
chirp mass and broaden its posterior \cite{Mehta2022}.  Our results show that
LoRA--DINGO captures both the additional parameter and its physical
correlations with the original GR parameters.  A representative full FTI joint
posterior is shown in Fig.~\ref{fig:fti_corner_full} in the Appendix.

\subsection{FTI measurability}

We investigate whether the adapted model can measure deviations from GR by
combining the posteriors of 20 independent simulated signals at network SNR 25.
Assuming a common deviation parameter $\dphi$, the joint posterior is
\begin{equation}
p(\dphi\mid d_{1:N})
\propto
\pi(\dphi)^{1-N}
\prod_{i=1}^{N}p(\dphi\mid d_i),
\label{eq:catalog_combination}
\end{equation}
where $\pi(\dphi)$ is the prior.  We consider three injected deviations,
$\dphi=-0.01, 0, +0.01$.

To quantify the preference for the sign of the deviation, we define
\begin{equation}
P_{\rm sign} =
\max\left\{
P(\dphi>0\mid d_{1:N}),
P(\dphi<0\mid d_{1:N})
\right\},
\end{equation}
and convert it into an equivalent one-sided Gaussian significance,
\begin{equation}
Z_{\rm sign}=\Phi^{-1}(P_{\rm sign}),
\end{equation}
where $\Phi$ is the cumulative distribution function of the standard normal
distribution.

\begin{figure}[t]
 \centering
 \includegraphics[width=\columnwidth]{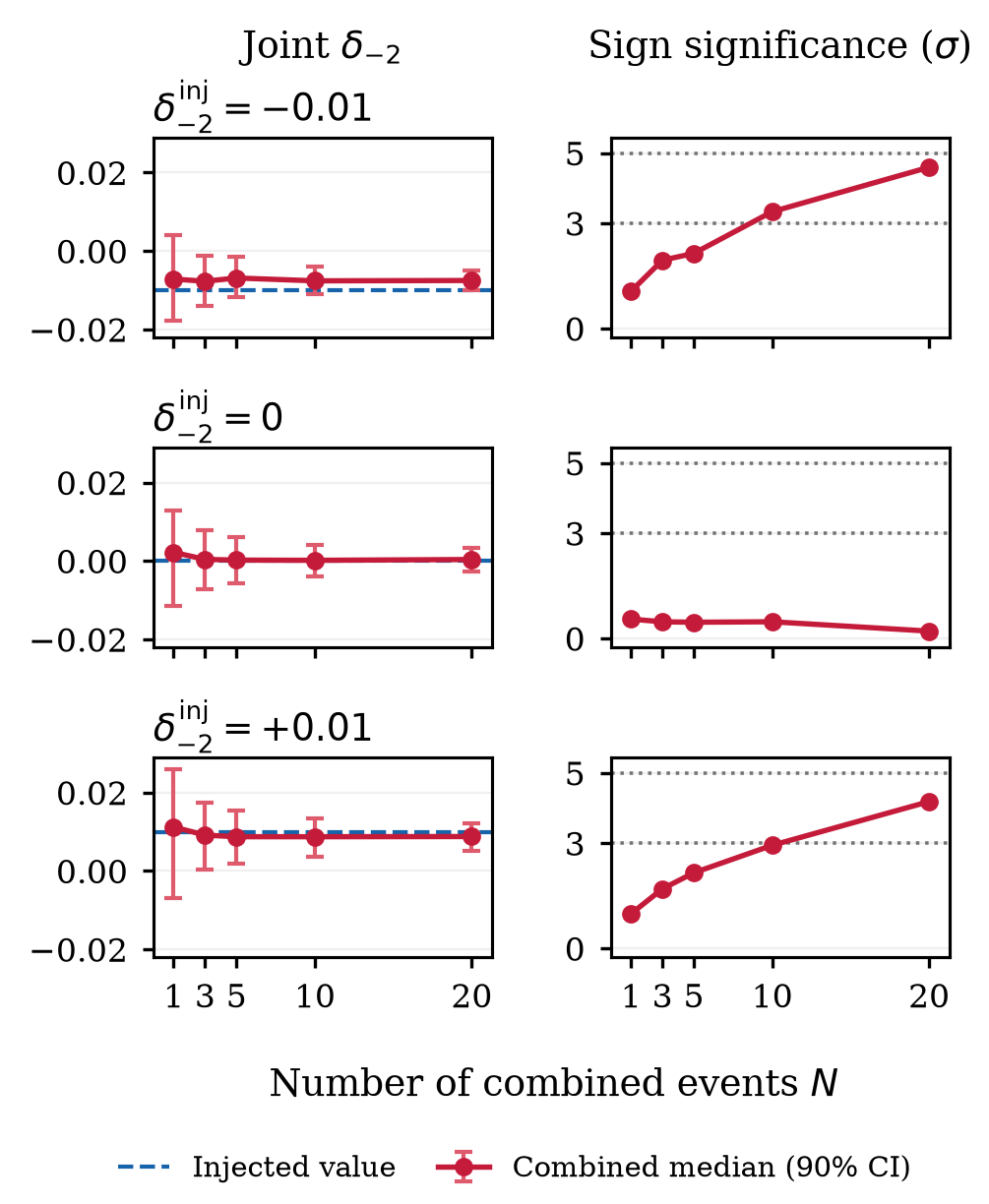}
 \caption{Accumulation of constraints for matched-model injections with a
common FTI deviation $\dphi=-0.01, 0, +0.01$ at network SNR 25.
In the left column, blue dashed lines mark the injected values.  Red points and
vertical bars show the combined posterior medians and central 90\% credible
intervals.  In the right column, red points show the equivalent sign significance,
with gray dotted lines at $3\sigma$ and $5\sigma$.  At each $N$, each
plotted statistic is the median over the event subsets analyzed.}
 \label{fig:measurability}
\end{figure}

At $N=20$, the corresponding posterior medians shown in
Fig.~\ref{fig:measurability} are $-0.00753$, $3.63\times10^{-4}$, and
$0.00877$, respectively.  The equivalent sign significances are $4.60\sigma$,
$0.21\sigma$, and $4.19\sigma$.  The GR injection remains consistent with zero,
while the two nonzero deviations show increasing significance as more events
are combined.

To test multi-event detectability across catalogs, we generate five
20-event sets for each nonzero injection ($\dphi=\pm 0.01$) and eight sets for
GR ($\dphi=0$) at fixed network SNR 25, and check whether the combined 90\%
credible interval excludes zero.  As summarized in
Table~\ref{tab:cumulative_detection}, the detection rate rises rapidly with $N$
while the false-positive rate stays below 10\%.  At $N=20$, all five nonzero
sets recover the correct sign and none of the eight GR sets trigger a false
positive.

\begin{table}[t]
\caption{Detection ($\dphi=\pm 0.01$) and false-positive ($\dphi=0$)
rates at fixed network SNR 25, defined by the combined 90\% credible interval
excluding zero (on the injected side for $\dphi=\pm 0.01$, and on either side
for $\dphi=0$).  Percentages for $N=3, 5, 10$ are averaged over subsets drawn
from each 20-event set, while the $N=20$ row reports the full-set percentages and counts.}
\label{tab:cumulative_detection}
\begin{ruledtabular}\begin{tabular}{cccc}
Combined & $\dphi=-0.01$ & $\dphi=0$ & $\dphi=+0.01$\\
events $N$ & (detection) & (false positive) & (detection)\\\hline
3 & 64.7\% & 6.1\% & 45.8\%\\
5 & 80.7\% & 6.4\% & 72.8\%\\
10 & 99.8\% & 6.9\% & 99.3\%\\
20 & 100\% (5/5) & 0\% (0/8) & 100\% (5/5) \\
\end{tabular}\end{ruledtabular}
\end{table}

\begin{figure}[t]
 \centering
 \includegraphics[width=\columnwidth]{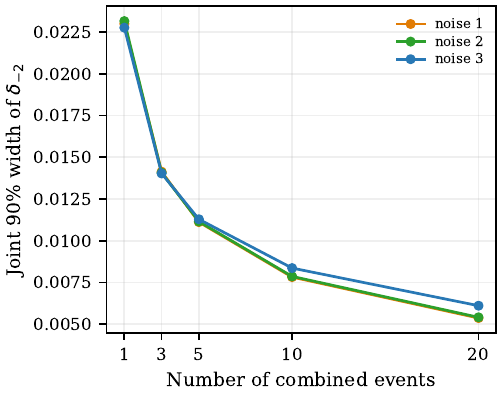}
 \caption{Robustness to noise fluctuations for GR injections ($\dphi=0$) at
 network SNR 25.  The joint 90\% credible-interval width is shown as the
 number of combined events increases for three independent noise realizations.}
 \label{fig:zero_catalog_stability}
\end{figure}

To assess robustness against noise fluctuations, we repeat the analysis with
three independent noise realizations for the GR injection.  As shown in
Fig.~\ref{fig:zero_catalog_stability}, all three realizations remain consistent
with GR at $N=20$, with offsets below $0.6\sigma$.  The credible intervals
also contract at similar rates as more events are combined, indicating that our
results are stable against the tested noise fluctuations.

\subsection{O4 observations}
We apply our physics-gated LoRA models to seven publicly available O4
gravitational-wave events from GWTC-4.0 \cite{GWTC4,GWTC4Parameterized,GWTC4PE}
whose detector-frame chirp masses lie within the pretrained model's prior range
and whose catalog network SNRs range from $9.4$ to $14.0$.  As summarized in
Table~\ref{tab:o4events}, the 90\% credible intervals of $\dphi$ include zero
for all seven events.  Consistent with expectations from signal strength, only
the lowest-SNR event (GW231223\_075055, $\mathrm{SNR}=9.4$) yields a nearly
prior-wide $\dphi$ interval, whereas all events with $\mathrm{SNR}\geq 10.5$
substantially tighten the posterior relative to the uniform prior.  The
inferred FTI chirp-mass posteriors are generally compatible with the published
GR-based estimates, with broader intervals reflecting the
$\mathcal{M}_c$--$\dphi$ degeneracy (and upper bounds near $19\,M_\odot$
limited by the pretrained DINGO prior).

\begin{table*}[t]
\caption{Results for seven O4 events using the FTI and modified-dispersion
adapters.  Chirp masses are detector-frame values, reported as medians with
90\% credible intervals in brackets; ``Our $\mathcal{M}_c/M_\odot$'' and
``FTI time'' correspond to the FTI run, and ``Our $\dphi$'' and ``Our $\bmd$''
report 90\% credible intervals.}
\label{tab:o4events}
\begin{ruledtabular}\begin{tabular}{lcccccc}
Event & SNR & Public $\mathcal{M}_c/M_\odot$ & Our $\mathcal{M}_c/M_\odot$ & Our $\dphi$ & Our $\bmd$ & FTI time (s)\\\hline
GW231020\_142947 & 12.0 & $10.01\,[9.37, 11.04]$ & $9.81\,[8.88, 11.89]$ & $[-0.0170, 0.0168]$ & $[-0.0479, 0.0419]$ & 20.57\\
GW231104\_133418 & 11.8 & $11.32\,[10.60, 12.43]$ & $10.86\,[9.52, 14.54]$ & $[-0.0182, 0.0245]$ & $[-0.0468, 0.0427]$ & 20.29\\
GW231110\_040320 & 11.5 & $18.09\,[16.60, 20.39]$ & $17.40\,[13.66, 18.76]$ & $[-0.0152, 0.0058]$ & $[-0.0473, 0.0452]$ & 20.19\\
GW231113\_200417 & 10.5 & $9.84\,[9.05, 10.68]$ & $9.70\,[7.99, 12.98]$ & $[-0.0291, 0.0266]$ & $[-0.0469, 0.0420]$ & 20.14\\
GW231118\_005626 & 10.7 & $17.51\,[15.98, 19.73]$ & $16.28\,[12.02, 18.61]$ & $[-0.0197, 0.0077]$ & $[-0.0468, 0.0464]$ & 19.84\\
GW231223\_075055 & 9.4 & $9.28\,[8.57, 9.96]$ & $9.87\,[7.57, 17.65]$ & $[-0.0451, 0.0476]$ & $[-0.0475, 0.0433]$ & 20.61\\
GW231224\_024321 & 14.0 & $8.48\,[8.13, 9.05]$ & $8.77\,[8.14, 13.68]$ & $[-0.0148, 0.0275]$ & $[-0.0480, 0.0405]$ & 21.01\\
\end{tabular}\end{ruledtabular}
\end{table*}

\subsection{Modified dispersion}
\begin{figure}[t]
\centering
\includegraphics[width=0.92\columnwidth]{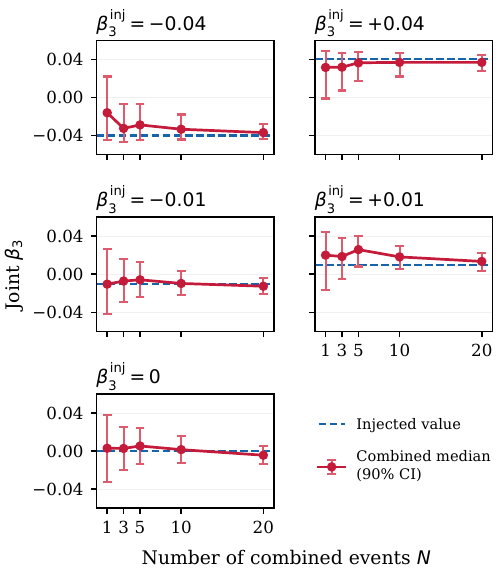}
\caption{Recovery of modified-dispersion injections at network SNR 25 for
injected values of $\bmd$ from $-0.04$ to $+0.04$.  In each panel, the blue
dashed line marks the injected value.  Red points and vertical bars show the
median and central 90\% credible interval of the joint posterior for the
first $N$ events.}
\label{fig:beta3_validation}
\end{figure}

We apply the same physics-gated LoRA configuration to the modified-dispersion
extension.  On 128 independent injections at network SNR 25 (1024 samples
each), $\bmd$ gives 50\% and 90\% empirical coverages of 53.1\% and 88.3\%,
with a KS $p$-value of 0.906.  Combining up to 20 simulated events at SNR 25
(Fig.~\ref{fig:beta3_validation}), the joint posteriors track injected $\bmd$
values from $-0.04$ to $+0.04$.  On the seven public O4 events
(Table~\ref{tab:o4events}), the 90\% credible intervals span nearly the full
90\% width ($[-0.045, 0.045]$) of the uniform prior and all contain $\bmd=0$.
This prior-dominated behavior is expected at $\mathrm{SNR}\sim 9.4\text{--}14.0$,
where phase shifts within $|\bmd|\leq 0.05$ are too small to be constrained by
single events, confirming that the adapter reverts to the prior rather than
producing spurious deviations.  Thus, the same adaptation scheme applies to both
source-dynamics and propagation effects; a representative joint posterior is
shown in Fig.~\ref{fig:beta3_corner_full} in the Appendix.

\subsection{Computational efficiency and portability}
For the FTI extension, the rank-16 physics-gated LoRA model contains 152,674
trainable parameters, only 0.042\% of the approximately $3.65\times10^8$
parameters in the original DINGO model (and 132,585, or 0.036\%, for modified
dispersion without the auxiliary branch).  Training takes 1.73 h for 300 epochs
on a single NVIDIA L20 GPU.  For comparison, the original DINGO study used
$5\times10^6$ intrinsic waveforms and required approximately ten days on an
NVIDIA A100 GPU \cite{Dax2021}.

We further evaluate inference efficiency on seven public O4 events using 2048
posterior samples and 30 GNPE iterations per event.  On the same NVIDIA L20
GPU, the original DINGO model requires a median of 10.89 s per event, compared
with 20.29 s for LoRA--DINGO.  Despite the 1.86-fold overhead, the adapted
model retains inference times of only tens of seconds per event.

\section{Conclusion}
We have introduced a physics-gated low-rank adaptation method that extends a pretrained DINGO model from $D$ to $D+1$ dimensions, enabling direct joint posterior inference $q(\theta,\lambda\mid d)$ while keeping the original network frozen. At $\lambda=0$, the pretrained GR conditional flow is recovered exactly. We demonstrate the applicability of our method to two distinct physical extensions, FTI $-1\mathrm{PN}$ and modified dispersion, through simulated injections and applications to real GW data.

The publicly released DINGO models represent a substantial investment in waveform simulations, network development, and training. Rather than training a new posterior estimator for each waveform extension, we reuse the pretrained network and learn only the corrections required by the additional physical parameter. For the FTI model, this requires approximately 30,000 simulated waveforms and 1.73 h of training on a single NVIDIA L20 GPU, with the number of trainable parameters corresponding to only 0.042\% of the original model. Combining the adapted flow with likelihood-based verification or neural importance sampling \cite{Dax2023} is a natural next step, though achieving high sampling efficiency in the extended $(D+1)$-dimensional parameter space requires further calibration of the joint proposal density.

Inspired by the success of large-scale pretraining and parameter-efficient adaptation in modern AI, our approach provides a practical way to extend existing neural posterior estimators to new physical parameters. This could lower the computational barrier for research groups to investigate their own waveform extensions, including environmental effects, orbital eccentricity, and modified propagation. The same principle could be applied to other GW sources, such as extreme-mass-ratio inspirals and double white dwarf binaries \cite{Yun2025,Cole2026,Korsakova2024}, as suitable pretrained models become available. We envision a future paradigm for GW inference built on pretrained foundation models that can be efficiently adapted to diverse downstream tasks.

\begin{acknowledgments}
This work was supported by the National Science and Technology Major Project of China (grant No. 2024ZD1100601), the National Key R\&D Program of China (grant No. 2021YFC2203002), and the National Natural Science Foundation of China (grant Nos. 12473075 and 12173071).
\end{acknowledgments}

\appendix

\section{Full joint posterior distributions}
\begin{figure*}[p]
\centering
\includegraphics[width=.88\textwidth]{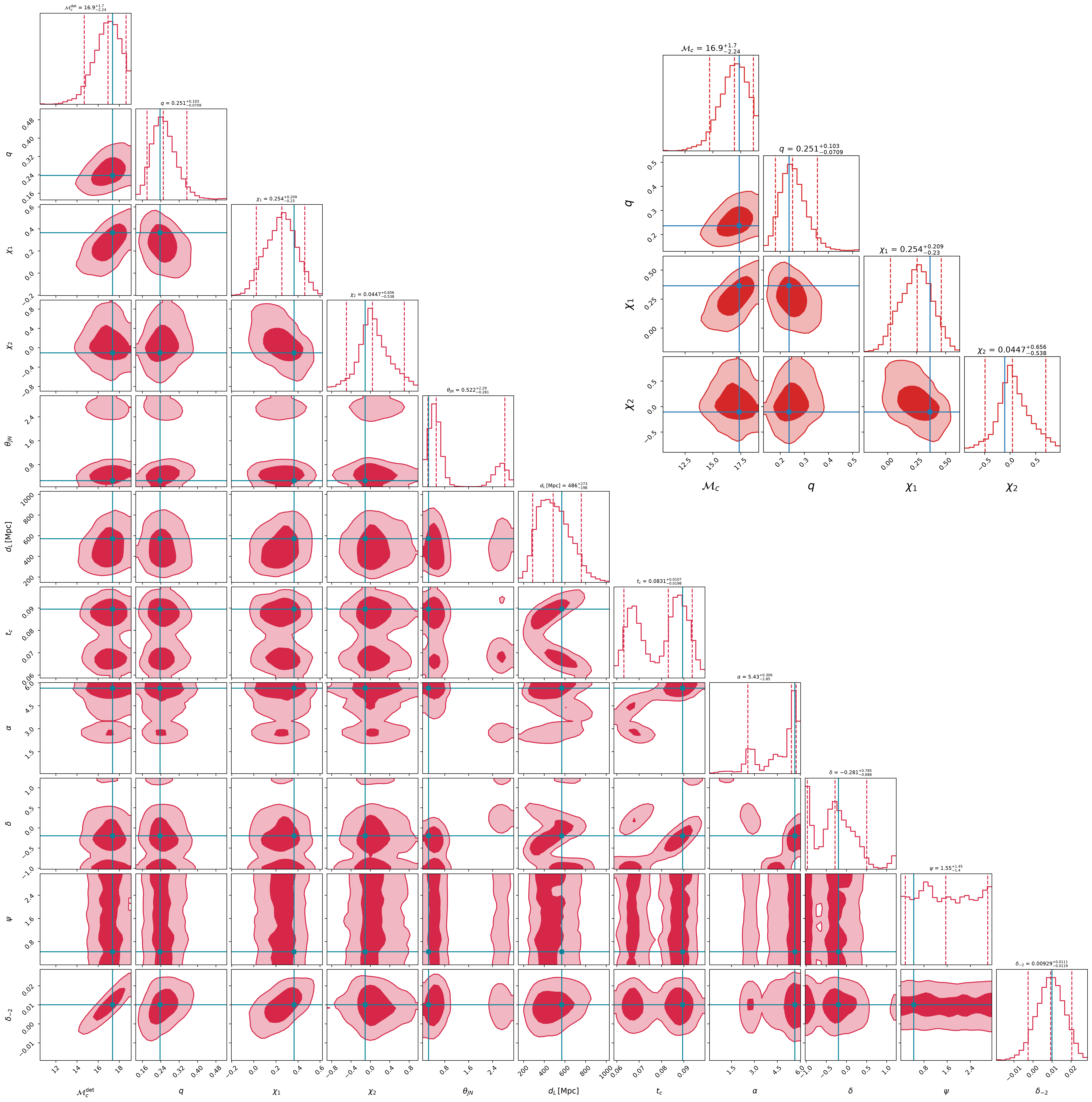}
\caption{Full 11-dimensional FTI joint posterior for a representative injection
at network SNR 25, with the mass--spin sector ($\mathcal{M}_c, q, \chi_1, \chi_2$)
enlarged in the upper-right inset.  Shaded contours show the 50\% and 90\%
credible regions, and solid lines with markers denote the injected values.}
\label{fig:fti_corner_full}
\end{figure*}

\begin{figure*}[p]
\centering
\includegraphics[width=.88\textwidth]{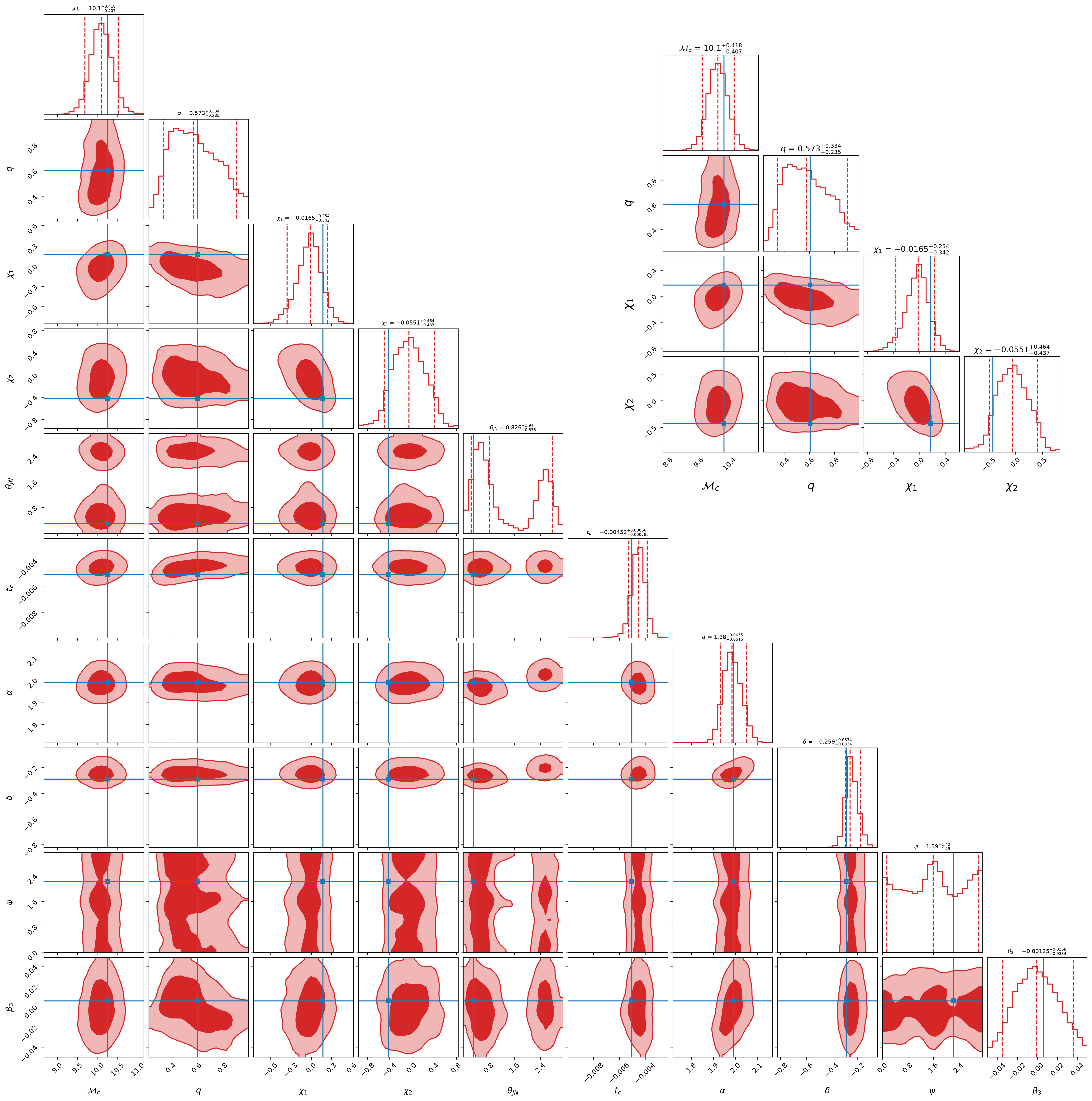}
\caption{Representative modified-dispersion joint posterior at network SNR 25
(excluding $d_L$), with the mass--spin sector ($\mathcal{M}_c, q, \chi_1, \chi_2$)
enlarged in the upper-right inset.  Shaded contours show the 50\% and 90\%
credible regions, and solid lines with markers denote the injected values.}
\label{fig:beta3_corner_full}
\end{figure*}

For completeness, Figs.~\ref{fig:fti_corner_full} and~\ref{fig:beta3_corner_full} show
representative joint posterior distributions at network SNR 25 for the FTI
and modified-dispersion extensions, respectively.  In both cases, the adapted
models recover the injected parameters across the joint parameter space,
preserving well-behaved posteriors for the original GR parameters while
capturing the expected correlations with the additional physical parameter
(such as the $\mathcal{M}_c$--$\dphi$ degeneracy in Fig.~\ref{fig:fti_corner_full}).

\end{document}